\documentclass[preprints,accept,moreauthors]{Definitions/mdpi}

\firstpage{1} 
\pubvolume{1}
\issuenum{1}
\articlenumber{0}
\pubyear{2026}
\copyrightyear{2026}
\externaleditor{Firstname Lastname} % More than 1 editor, please add `` and '' before the last editor name
\datereceived{4 November 2026} 
\daterevised{9 December 2026} % Comment out if no revised date
\dateaccepted{11 December 2026} 
\datepublished{ } 

\usepackage{dcolumn}
\usepackage{bm}
\usepackage{esint}
\usepackage{mathtools}
\usepackage{hhline}

\Title{Plasmon-Enhanced Photon Drag in a Gated Strip}

\Author{Danil A. Rodionov $^{1,}$*\orcidA{} and Igor V. Zagorodnev $^{1,2}$\orcidB{}}

\AuthorNames{Danil A. Rodionov, Igor V. Zagorodnev}

\address{%
$^{1}$ \quad Kotelnikov Institute of Radioengineering and Electronics of Russian Academy of Sciences, Moscow~125009,~Russia
\\
$^{2}$ \quad HSE University, Faculty of Physics, Moscow 101000, Russia
}

\corres{Correspondence: rodionov.da@phystech.edu}

\abstract{We develop a theory of the plasmon-enhanced photon drag effect (PDE) in a gated two-dimensional electron system (2DES) in the form of an infinitely long strip. The 2D system is separated from a perfectly conducting back gate by a thin dielectric layer, ensuring that the system is in the fully screened limit. By solving the coupled hydrodynamic and Maxwell equations, we derive exact analytical expressions for both the dc photocurrent and the photovoltage to second order in the electric field. We demonstrate that bright plasmons significantly enhance the photocurrent, with the enhancement factor being proportional to the square of the ratio of the plasmon mean free path to the strip width. The photovoltage depends on both the longitudinal and transverse wavevector components, leading to antiresonances of comparable magnitude near the frequencies of both bright and dark plasmons. The antiresonance maxima scale linearly with the ratio of the plasmon mean free path to the strip width.}


\newcommand{\Tr}[1]{\text{Tr}\left[#1\right]}
\renewcommand{\Re}[1]{\text{Re}\left[#1\right]}
\renewcommand{\Im}[1]{\text{Im}\left[#1\right]}
\DeclareMathOperator{\sinc}{sinc}

\begin{document}

%%%%%%%%%%%%%%%%%%%%%%%%%%%%%%%%%%%%%%%%%%
\section{Introduction}

Photocurrents and photovoltages are central to modern optoelectronics and terahertz detection \citep{Kasap2013,Eginligil2024}. Providing a direct electrical readout of radiation, these phenomena can occur even in unbiased structures, making them highly attractive for sensitive and tunable devices. Among various nonlinear mechanisms, the photon drag effect (PDE) plays a special role \citep{Ganichev2006,Nabet2023}. A distinct but related class of light-dragging phenomena has recently been investigated in semiconductor quantum-dot systems \citep{Idrees2026a,Idrees2026b,Idrees2025}.

Driven by the momentum of an electromagnetic field, the PDE involves the generation of a dc current in a conducting medium via the transfer of light momentum to the charge carriers. This phenomenon was first explored in 3D systems in the nonresonant regime \citep{Barlow1958}, i.e., at excitation frequencies far from the natural frequencies of the system. In this regime, individual charge carriers are dragged by photons, and the magnitude of the generated photocurrent is proportional to the carrier concentration.  In contrast, a resonant PDE can arise, for example, upon the excitation of plasma oscillations (plasmons). Under these conditions, the radiation drags the collective plasmon mode as a whole rather than isolated carriers. This leads to a resonant frequency and concentration dependence, giving rise to a characteristically nonlinear scaling of the photocurrent and photovoltage with the \mbox{carrier density.}

A distinctive feature of the PDE in a 2DES is that the current is dragged only by the tangential component of the wavevector, and its magnitude depends substantially on the polarization of the radiation \citep{Karch2010,Glazov2014}. The plasmonic enhancement of this effect has long been a subject of active research. The foundational concept of plasmonic rectification and photon drag in 2DESs stems from the classic work of Dyakonov and Shur \citep{Dyakonov1996}, who demonstrated that the conventional hydrodynamic nonlinearity underlies these nonlinear effects. Since then, plasmonic rectification in field-effect-transistor channels has been extensively investigated \citep{Knap2002,Muravev2012,Bandurin2018,Gorbenko2019}. This hydrodynamic framework was subsequently extended to model polarization-dependent and helicity-driven plasmonic currents in spatially homogeneous 2DESs \citep{Popov2016}. More recently, photon-drag responses associated with metal--2DES junctions and partially gated structures have also been analyzed \citep{Svintsov2025,Moiseenko2025}.

The present work addresses the plasmon-enhanced photon drag effect in a laterally confined, finite-width 2DES strip, driven by the conventional hydrodynamic nonlinearity, for which both side boundaries and the self-consistent standing-wave plasmon modes determine the response. While studies of plasmon dispersion are typically conducted in infinite 2DESs, such systems are not very suitable for investigating the resonant PDE due to momentum conservation. To break translational invariance and enable light–plasmon coupling, realistic structures must incorporate lateral boundaries. The resulting confinement makes practical devices inherently bounded, which severely complicates the theoretical framework. Indeed, a fully analytical treatment of plasmons, even in the linear regime and under the local Drude–Ohm approximation, is possible only in certain limiting \mbox{cases \citep{Volkov1988,Svintsov2018,Sokolik2021,Margetis2020,Zagorodnev2023,Rodionov2025,Khisameeva2026}.}

In this study, we consider a 2DES confined within an infinitely long strip of finite width. In contrast to the effectively one-dimensional carrier dynamics considered in \mbox{Refs.~\citep{Dyakonov1996,Popov2016,Gorbenko2019,Svintsov2025,Moiseenko2025},} our approach explicitly retains both transverse and longitudinal components of electron motion. This allows us to describe plasmon modes that are quantized across the strip and propagate along it, and consequently to account for the response to both transverse and longitudinal components of the in-plane wavevector of the incident radiation. The key advantage of the geometry considered is that in the fully screened limit, where all characteristic lengths exceed the distance to the gate, it allows us to obtain an exact analytical description of the linear plasmon response and, based on it, derive analytical expressions for the quadratic dc photocurrent and photovoltage. We demonstrate that the transverse confinement gives rise to two distinct families of plasmon modes: bright modes, which couple efficiently to incident radiation, and dark modes, which require oblique incidence for their excitation. We further show that the resonant photocurrent enhancement is associated with bright plasmons and scales as the square of the ratio of the plasmon mean free path to the strip width. In contrast, the photovoltage exhibits both resonant and antiresonant features associated with bright and dark modes, with the antiresonance maxima scaling linearly with this ratio.

Our work is structured as follows. First, in Section~\ref{sec:equations}, we present the hydrodynamic equations and Maxwell's equations, as well as the general consequences that follow from them. Then, in Section~\ref{sec:linear_response}, we solve them self-consistently in the linear regime and identify the contribution associated with plasmon excitation. In Section~\ref{sec:quadratic_response} we find the quadratic dc photocurrent and photovoltage of the system. Finally, in Section~\ref{sec:discussion}, we discuss the results obtained and provide quantitative estimates for relevant 2DESs.

%%%%%%%%%%%%%%%%%%%%%%%%%%%%%%%%%%%%%%%%%%
\section{Key Equations \label{sec:equations}}

\begin{figure}[H]
	\centering
	\includegraphics[width=8 cm]{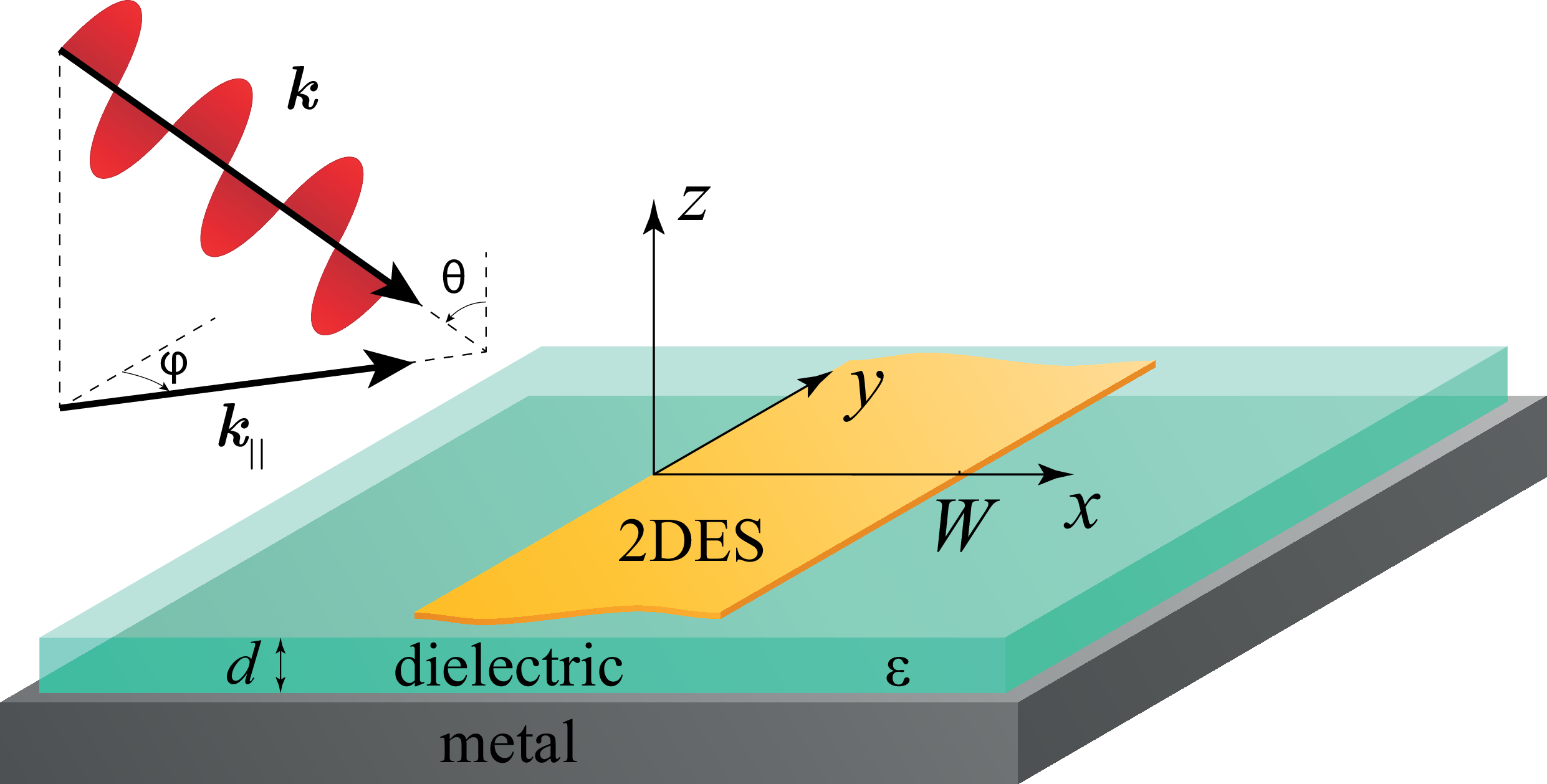}
	\caption{
		Schematic view of the system. The 2D electron system is situated at the interface between vacuum and a dielectric substrate, with a metal gate on the back side of the substrate. The inset illustrates the orientation of the incident wavevector, defined by the incidence angle $\theta$ and the azimuthal angle $\varphi$.
	}
	\label{fig:1}
\end{figure}

We study the response of charge carriers in a 2DES in the form of a strip of width $W$. This strip is separated from a perfectly conducting metallic gate by a dielectric substrate of permittivity $\varepsilon$ and thickness $d$ along the $z$ direction. The system is schematically represented in Figure~\ref{fig:1}. Throughout this work, we use Gaussian units.

 We begin the discussion with the basic equations of charge-carrier dynamics and consider the Euler equation
\begin{equation}
    m \partial_t\bm{v} + m \left(\bm{v}\cdot\bm{\nabla}\right)\bm{v} + m \gamma \bm{v} = e \bm{E} + \frac{e}{c}B_z R \bm{v},
    \label{eq:Euler_equation}
\end{equation}
together with the continuity equation
\begin{equation}
    \partial_t n + \bm{\nabla}\cdot n\bm{v} = 0,
    \label{eq:continuaty_equation}
\end{equation}
where $\bm{v}$ is the 2D velocity, $n$ is the 2D carrier concentration, $\bm{E}$ is the tangential component of the electric field, and $B_z$ is the normal component of the magnetic field. For brevity, we have omitted the dependence of all these quantities on the two-dimensional coordinate $\bm{r} = (x, y)$ and time $t$. Here $\bm{\nabla}$ is the two-dimensional nabla operator, $R = i\sigma_2$ with $\sigma_2$ being the second Pauli matrix, and $m$, $e$, and $\gamma$ are the effective mass, charge, and inverse momentum relaxation time of the charge carriers, respectively. As is standard, we neglect the compressibility of the electron fluid by omitting the pressure gradient \mbox{term \citep{Fetter1986,Gunyaga2023}.} At the edges of the strip, the normal component of the carrier velocity vanishes, reflecting the absence of current flow across the boundaries.

Equations \eqref{eq:Euler_equation} and \eqref{eq:continuaty_equation} can be used to derive an integral relation between the current and voltage in the system, which, in particular, describes the stationary Hall effect in the strip. We multiply the Euler equation by $n/e$ and use the identity $n\partial_t v_i + n v_j \partial_j v_i = \partial_t(n v_i) + \partial_j(n v_j v_i)$, derived from the continuity equation \eqref{eq:continuaty_equation} and the properties of differentiation. Summation over repeated indices is implied. Recall that the tensor $\Pi_{ij} = m n v_i v_j$ appearing in this identity is the momentum flux density tensor \citep{Pitaevskii2012}. Integrating the resulting equation across the strip, subject to the boundary conditions on the velocity, and separating the dc part of each term, we obtain
\begin{gather}
    \int\limits_{0}^{W}\left\{-\frac{B_z}{ec} j_y + \frac{1}{e}\partial_y \Pi_{yx}\right\}^{dc}dx = \int\limits_{0}^{W} \left\{ n E_x \right\}^{dc}dx,
    \label{eq:integral_connection_x}
    \\
    \int\limits_{0}^{W}\left\{ \frac{m \gamma}{e^2} j_y + \frac{B_z}{ec} j_x + \frac{1}{e}\partial_y \Pi_{yy} \right\}^{dc}dx = \int\limits_{0}^{W}\left\{ n E_y \right\}^{dc}dx,
    \label{eq:integral_connection_y}
\end{gather}
where $\bm{j} = e n \bm{v}$ is the current density. We set the integrated current across the strip $\int_0^W j_x dx$ to zero, as no net current flows through the edges of the 2DES. As will be shown below, all terms associated with the momentum flux density tensor vanish for the response to a plane monochromatic wave.

The Euler equation \eqref{eq:Euler_equation} and the continuity equation \eqref{eq:continuaty_equation} govern the charge density and current dynamics inside the strip. For a self-consistent solution, one must account for the electromagnetic field induced by these carrier dynamics, derived from Maxwell's equations. In the fully screened limit, for which the plasmon wavelength is much greater than the distance to the gate, and in the quasistatic limit, where $\omega d/c\ll 1$, the tangential electric field and the normal magnetic field in the plane of the strip take the following form \citep{Rodionov2025}:
\begin{equation}
    \bm{E} = \bm{E}^{ext} - \frac{4\pi d}{\varepsilon} \bm{\nabla} e\delta n,
    \quad
    B_z = B_z^{ext}.
    \label{eq:fields}
\end{equation}
Here $\delta n = n - n_s$ denotes the concentration deviation from the equilibrium value $n_s$, which is assumed to be homogeneous. The external field, denoted by the superscript $ext$, corresponds to the solution in the absence of the strip and represents a superposition of the incident wave and the wave reflected from the dielectric–metal system. In this work, we study the response of the system to a plane monochromatic wave with real frequency $\omega$ and wavevector:
\begin{equation}
	\bm{k} = \frac{\omega}{c} \left(\sin\varphi \sin\theta, \cos\varphi \sin\theta, -\cos\theta\right)^T.
	\label{eq:wavevector}
\end{equation}
In this case, the external field can be written in terms of the amplitudes $E_0^p$ and $E_0^s$ of the p- and s-polarized components of the incident electric field as
\begin{gather}
    \bm{E}^{ext} = \Re{ \left(E_0^p (1 - r_p) \bm{e}^p_{\parallel} + E_0^s(1 + r_s) \bm{e}^s_{\parallel}  \right)e^{i \left( \bm{k}_\parallel \bm{r} - \omega t \right)}},
    \nonumber
    \\
    B_z^{ext} = \Re{-E_0^s (1 + r_s) e^p_z e^{i \left( \bm{k}_\parallel \bm{r} - \omega t \right)}},
\end{gather}
where we use the unit polarization vectors $\bm{e}_p = (\sin\varphi \cos\theta, \cos\varphi \cos\theta, \sin\theta)^T$ and $\bm{e}_s = (\cos\varphi, -\sin\varphi, 0)^T$ for the incident wave. Here and throughout the text, by ``$\parallel$'' we denote the tangential component of a three-dimensional vector. The quantities $r_s$ and $r_p$ are the amplitude reflection coefficients from the substrate–metal system, and in the fully screened limit, they are equal to
\begin{equation}
	r_s = -1 - 2i k_z d, \quad r_p = 1 + \frac{2i}{\varepsilon}\left[k_z + (\varepsilon-1)\frac{\omega^2}{k_z c^2}\right]d
	\label{eq:r_coefficients}
\end{equation}
under the condition $\cos\theta \gg (\varepsilon-1)\omega d/(\varepsilon c)$. These coefficients are calculated in Appendix~\ref{app:A}. The contribution to the electric field, proportional to the concentration deviation $\delta n$, is associated with the dynamics of charge carriers and is determined by the capacitive properties of the system. The total magnetic field is determined solely by the external wave because, in the quasistatic limit, the inductive properties of the strip can be neglected \citep{Rodionov2025}.

We solve the resulting system of Equations \eqref{eq:Euler_equation}, \eqref{eq:continuaty_equation}, \eqref{eq:fields} by the method of successive approximations. To this end, we represent all functions of coordinates and time as follows:
\begin{equation*}
    a(\bm{r},t) = a^{(1)}(\bm{r},t) + a^{(2)}(\bm{r}) + ...
\end{equation*}
where the superscripts $(1)$ and $(2)$ denote the linear and quadratic dc contributions with respect to the electric field amplitude of the incident wave. Substituting this expansion into the system of equations and collecting terms linear in the external field, we first solve the linearized system for the first-order response. Subsequently, using Equations~\eqref{eq:integral_connection_x} and \eqref{eq:integral_connection_y}, we determine the integral current along the strip and the photovoltage between its edges.

%%%%%%%%%%%%%%%%%%%%%%%%%%%%%%%%%%%%%%%%%%
\section{The Linear Response \label{sec:linear_response}}

To analyze the linear response, it is convenient to express all functions $a^{(1)}(\bm{r},t)$ in terms of the complex amplitude $a^{(1)}(x)$:
\begin{equation*}
    a^{(1)}(\bm{r},t) = \Re{a^{(1)}(x)e^{i(k_y y - \omega t)}}.
\end{equation*}
Then, in the linear approximation, the Euler equation \eqref{eq:Euler_equation} and the continuity equation \eqref{eq:continuaty_equation} take the following forms, respectively:
\begin{gather}
    \bm{j}^{(1)}(x) = \sigma(\omega) \bm{E}^{(1)}(x),
    \label{eq:Euler_equation_linear}
    \\
    -i\omega e \delta n^{(1)}(x) + \bm{\nabla} \cdot \bm{j}^{(1)}(x) = 0,
    \label{eq:continuaty_equation_linear}
\end{gather}
where $\bm{\nabla}$ denotes the nabla operator with the substitution $\partial_y \to i k_y$. The first equality corresponds to local Ohm's law with the dynamic conductivity $\sigma(\omega) = n_s e^2/[m(\gamma - i\omega)]$ given by the Drude model. The total electric and magnetic fields inside the strip are
\begin{gather}
    \bm{E}^{(1)}(x) = \bm{E}^{ext}_0 e^{i k_x x} - \frac{4\pi d} {\varepsilon}\bm{\nabla} e\delta n^{(1)}(x),
    \label{eq:E_linear}
    \\
    B_z^{(1)}(x) = \frac{c}{\omega} \bm{k}_{\parallel} \cdot R\bm{E}^{ext}_0 e^{i k_x x},
    \label{eq:B_linear}
\end{gather}
where $\bm{E}^{ext}_0$ denotes the amplitude of the tangential electric field:
\begin{equation}
    \bm{E}_0^{ext} = (1 - r_p)E_0^p\bm{e}_{||}^p + (1 + r_s)E_0^s\bm{e}_{||}^s.
    \label{eq:Eext_0}
\end{equation} 
The system of Equations \eqref{eq:Euler_equation_linear}--\eqref{eq:E_linear}  can be combined into a single equation for the current density
\begin{equation}
    \left[\sigma^{-1}(\omega) I - i\frac{4\pi d}{\varepsilon\omega}
    \bm{\nabla} \otimes \bm{\nabla} \right] \bm{j}^{(1)}(x) = \bm{E}^{ext}_0 e^{i k_x x}
    \label{eq:equation_current}
\end{equation}
with the boundary conditions $j_x^{(1)}(0) = j_x^{(1)}(W) = 0$. Here, $\nabla \otimes \nabla$ is the tensor product of two nabla operators, corresponding to the gradient of the divergence, and $I$ denotes the $2\times 2$ identity matrix.

The solution of Equation~\eqref{eq:equation_current} for the current can be written in the form
\begin{equation}
    \bm{j}(x) = \sigma(\omega) \left[\bm{E}_0^{ext} e^{i k_x x} - \bm{\nabla} \psi(x)\right].
    \label{eq:current_tot}
\end{equation}
From a physical point of view, this form follows from the fact that, in the quasistatic limit, the induced electric field is described only by the electric potential $\psi$ and, accordingly, is equal to $-\bm{\nabla} \psi(x)$ \citep{Rodionov2025}. Then the equation for $\psi$ is
\begin{equation}
    \left( \partial_x^2 + i\frac{\varepsilon\omega}{4\pi d \sigma(\omega)} - k_y^2 \right)\psi(x) = i \bm{k}_{||}\bm{E}^{ext}_0 e^{i k_x x}
    \label{eq:wave_equation}
\end{equation}
with the boundary conditions $E_{0x}^{ext} = \partial_x\psi(0)$ and $E_{0x}^{ext} e^{i k_x W} = \partial_x\psi(W)$. 

In this work, we consider the response to long-wavelength radiation. Therefore, throughout the remainder of this work, we present all equations and their solutions only to first order in the small parameters $k_x W$ and $k_y W$. This accuracy is sufficient because the drag current quadratic in the incident wave amplitude is proportional to the wavevector.

The resulting wave Equation \eqref{eq:wave_equation} is characterized by a complex-valued wavevector $q_x$, given by
\begin{equation}
    q_x = \sqrt{i\frac{\varepsilon\omega}{4\pi d \sigma(\omega)}} = \frac{\omega}{v_{pl}}\sqrt{1 + i\frac{\gamma}{\omega}}.
\end{equation}
Here $v_{pl} = \sqrt{4\pi d n_s e^2/(\varepsilon m)}$ is the velocity that determines the plasmon dispersion in the fully screened limit \citep{Chaplik1972}. The real and imaginary parts of the wavevector characterize the wavelength and the mean damping length of the oscillations, respectively. In the weak-damping limit, when $\omega \gg \gamma$, the real part of the wavevector becomes $q_x' = \omega/v_{pl}$, while its imaginary part is $q_x''=\gamma/(2 v_{pl})$.

Explicitly, the solution to the wave Equation \eqref{eq:wave_equation} is
\begin{equation}
    \psi(x) = -E^{ext}_{0x}\frac{\sin q_x\left(\frac{W}{2} - x\right)}{q_x \cos \frac{q_x W}{2}} + 
    i E^{ext}_{0y}\frac{k_y}{q_x^2} - i E^{ext}_{0x} \frac{k_x \left(q_x W \cos q_x x - \sin q_x W\right)}{q_x^2 \sin q_x W}.
\end{equation}
In Equation~\eqref{eq:current_tot}, we represent the electric field as the sum of an external field, associated with the incident wave and its reflection from the ``substrate–metal'' system, and an induced field, arising from the motion of charge carriers in the strip and described by the electric potential $\psi$. Since the current density and the concentration deviation are expressed in terms of the electric field, the same decomposition applies to these functions:
\begin{equation}
	\begin{array}{cc}
		\bm{E}^{ext}(x) = \bm{E}^{ext}_0(1 + i k_x x), & \quad \bm{E}^{ind} = -\bm{\nabla}\psi(x),
		\\
		\bm{j}^{ext}(x) = \sigma(\omega)\bm{E}^{ext}(x), & \quad \bm{j}^{ind}(x) = \sigma(\omega)\bm{E}^{ind}(x),
		\\
		\delta n^{ext}(x) = -\frac{i}{e\omega}\bm{\nabla}\cdot\bm{j}^{ext}(x), & \delta n^{ind}(x) = -\frac{i}{e\omega}\bm{\nabla}\cdot\bm{j}^{ind}(x),
		\\
		B_z^{ext}(x) = \frac{c}{\omega} \bm{k}_{\parallel} \cdot R\bm{E}^{ext}(x), & \quad B_z^{ind}(x) = 0.
	\end{array}
	\label{eq:ext_ind}
\end{equation}

We expand each of these quantities in powers of the in-plane wavevector components $k_\parallel = (k_x,k_y)$. This yields a zeroth-order contribution, which is present even at normal incidence, and first-order corrections proportional to $k_x$ and $k_y$, which describe the leading changes in the linear response at oblique incidence. The photon-drag response is determined by cross terms between the zeroth- and first-order contributions. Note that the coefficients of all terms generally depend on the frequency of the incident wave. The expansion is performed only with respect to the in-plane components of the wavevector. The resulting expressions are summarized in Table~\ref{tab:1}.

\begin{table}[H]
\caption{Expansion of the linear-response amplitudes into external and induced contributions, retaining terms up to first order in the in-plane wavevector $\mathbf{k}_\parallel = (k_x,k_y)$. For each contribution, the table presents the zeroth-order term in $\mathbf{k}_\parallel$ and the first-order corrections proportional to the transverse ($k_x$) and longitudinal ($k_y$) components of the wavevector. The corresponding expansion of the current density $\mathbf{j}^{(1)}$ follows directly from local Ohm's law \eqref{eq:Euler_equation_linear}.}
	\label{tab:1}
	\small
	\begin{adjustwidth}{-\extralength}{0cm}
		\renewcommand{\arraystretch}{1.3}
		\resizebox{\linewidth}{!}{
		\begin{tabular}{c|ccc|ccc}
		\noalign{\hrule height 0.8pt}
			& \multicolumn{3}{c|}{\textbf{External}}  & \multicolumn{3}{c}{\textbf{Induced}}   \\ 
			& \textbf{Zeroth-Order in} \boldmath{$k_\parallel$} & \boldmath{$k_x$} & \boldmath{$k_y$} & \textbf{Zeroth-Order in} \boldmath{$k_\parallel$} & \boldmath{$k_x$} & \boldmath{$k_y$} \\ 
			\hline
			$E_x^{(1)}$         & $E_{0x}^{ext}$ & $ i k_x x E_{0x}^{ext}$ & 0 & $-\frac{\cos q_x (\frac{W}{2} - x)}{\cos \frac{q_x W}{2}} E_{0x}^{ext}$& $-i k_x W \frac{\sin q_x x}{\sin q_x W} E_{0x}^{ext}$& 0\\
			$E_y^{(1)}$         & $E_{0y}^{ext}$ & $i k_x x E_{0y}^{ext}$ & 0 & 0 & 0 & $i \frac{k_y}{q_x} \frac{\sin q_x (\frac{W}{2} - x)}{\cos \frac{q_x W}{2}}E_{0x}^{ext}$\\
			$\delta n^{(1)}$    & 0 & $\frac{k_x \sigma(\omega)}{e\omega} E_{0x}^{ext}$& $\frac{k_y \sigma(\omega)}{e\omega} E_{0y}^{ext}$ & $i \frac{\sigma(\omega)q_x}{e\omega} \frac{\sin q_x (\frac{W}{2} - x)}{\cos \frac{q_x W}{2}}E_{0x}^{ext}$ 
			& $-\frac{\sigma(\omega) q_x W k_x}{e\omega} \frac{\cos(q_x x)}{\sin(q_x W)} E_{0x}^{ext}$& 0\\
			$B_z^{(1)}$         & 0 & $\frac{c k_x}{\omega} E_{0y}^{ext}$ & $-\frac{c k_y}{\omega} E_{0x}^{ext}$ & 0 & 0 & 0\\
		\noalign{\hrule height 0.8pt}
		\end{tabular}
		}
	\end{adjustwidth}
	
\end{table}

The induced contributions listed in Table~\ref{tab:1} exhibit two families of plasmon resonances. In the low-damping limit, the resonances occur when $\cos (q_x'W/2) = 0$ or $\sin (q_x'W/2) = 0$. The modes associated with the former condition are referred to as bright plasmons because they couple efficiently to long-wavelength radiation. Owing to the even symmetry of their transverse electric-field component $E_x$ with respect to the center of the strip, they have a nonzero overlap with the spatially uniform external field and can therefore be excited even at normal incidence. By contrast, the modes associated with the latter condition are referred to as dark plasmons. Their $E_x$ component is odd with respect to the center of the strip, resulting in a vanishing overlap with a spatially uniform external field. Within the excitation geometry considered, these modes can therefore be excited only when the incident wave has a nonzero transverse wavevector component $k_x$. The resonance frequencies of both bright and dark plasmon modes are given by
\begin{equation}
    \omega_n = v_{pl}\left(\frac{n\pi}{W}\right), \quad n=1,2\ldots.
    \label{eq:frequency}
\end{equation}
The full width at half maximum of these resonances is $\gamma$, with odd and even values of $n$ corresponding to bright and dark modes, respectively \citep{Zagorodnev2023}. Both types of modes are size-quantized due to the finite width of the strip. In addition, the strip supports an edge plasmon, which is a fundamental mode with no transverse nodes and a current flowing along the strip. Unlike the size-quantized modes, the edge plasmon has a gapless (acoustic) dispersion with a velocity smaller than the speed of light. Consequently, its dispersion lies below the light cone, preventing its excitation by an incident plane wave due to the absence of the required in-plane momentum matching \citep{Rodionov2023}.

The polarization dependence of plasmon excitation is determined by the orientation of the in-plane electric field relative to the strip. At longitudinal incidence ($\varphi=0$), the electric field of an $s$-polarized wave is directed across the strip, whereas that of a $p$-polarized wave is directed along it. At transverse incidence ($\varphi=\pi/2$), these orientations are interchanged. Thus, the incident polarization and azimuthal angle determine the strength of the transverse electric-field component driving the plasmon oscillations.

%%%%%%%%%%%%%%%%%%%%%%%%%%%%%%%%%%%%%%%%%%
\section{The Quadratic dc Response \label{sec:quadratic_response}}

To determine the net current along the strip and the potential difference between its edges, we utilize the integral relations \eqref{eq:integral_connection_x} and \eqref{eq:integral_connection_y}, retaining only the terms quadratic in the incident wave amplitude. Since all linear-response functions are proportional to $e^{i k_y y - i \omega t}$, the dc component of the product of any two such functions, $a^{(1)}(\bm{r},t)$ and $b^{(1)}(\bm{r},t)$, can be expressed in terms of their complex amplitudes as $\frac{1}{2}\Re{\overline{a}^{(1)}(x) b^{(1)}(x)}$. This product is independent of the $y$ coordinate, meaning that all quadratic-response quantities are uniform along the strip. This uniformity ensures that all terms involving the momentum flux density tensor vanish, as does the dc electric field along the strip, which is proportional to $\partial_y\delta n^{(2)}(x)$ according to Equation~\eqref{eq:fields}. Given that the net photocurrent along the strip is $J = \int_0^W j_y^{(2)}(x)dx$ and the photovoltage between its edges is $U = -\int_0^W E_x^{(2)}(x)dx$, we finally obtain
\begin{gather}
    U =  \frac{1}{2}\int\limits_{0}^{W} \Re{\frac{\delta \overline{n}^{(1)}(x)}{n_s}E_x^{(1)}(x)+ \frac{\overline{B}_z^{(1)}(x)}{e n_s c}j_y^{(1)}(x)}dx,
    \label{eq:voltage}
    \\
    \frac{J}{\sigma(0)} = \frac{1}{2}\int\limits_{0}^{W} \Re{\frac{\delta \overline{n}^{(1)}(x)}{n_s}E_y^{(1)}(x) - \frac{\overline{B}_z^{(1)}(x)}{e n_s c}j_x^{(1)}(x)}dx,
    \label{eq:current}
\end{gather}

From the expressions derived for the photocurrent \eqref{eq:current} and photovoltage \eqref{eq:voltage}, two contributions associated with the electric and magnetic components of the Lorentz force can be clearly distinguished. In addition, owing to the decomposition of the linear response into external and induced contributions according to Equation~\eqref{eq:ext_ind}, the quadratic response contains a term proportional to the product of external contributions, which characterizes the classical nonresonant drag effect, while the remaining terms involve the induced contribution. The latter are responsible for the resonant drag effect.

Following the standard approach for describing the polarization dependence of the quadratic response, we use the Stokes parameters $S_i$ of the incident wave, which, for linear polarization, read
\begin{equation}
    S_0 = |E_0|^2, \qquad S_1 = S_0 \cos 2\Pi, \qquad S_2 = S_0 \sin 2\Pi, \qquad S_3 = 0,
    \label{eq:Stokes}
\end{equation}
where the polarization angle is introduced such that $E_0^p = E_0 \cos\Pi$ and $E_0^s = E_0 \sin\Pi$. Any quadratic-response quantity can be expanded in terms of the Stokes parameters of Equation~\eqref{eq:Stokes}. The corresponding procedure is described in Appendix~\ref{app:B}. Table~\ref{tab:2} lists the expansion coefficients for the photocurrent and photovoltage with respect to the \mbox{Stokes~parameters:}
\begin{equation}
    J/\sigma(0) = \sum_i \left(\alpha_i^{NR} + \alpha_i^{R}\right) S_i,
    \quad
    U = \sum_i \left(\beta_i^{NR} + \beta_i^{R}\right) S_i,
    \label{eq:exp_J_U}
\end{equation}
where the coefficients with the superscripts NR and R correspond to the nonresonant and resonant contributions, respectively. For each coefficient, we further separate the terms associated with the electric and magnetic parts of the Lorentz force. The dimensionless parameters $\xi_i$ characterize the influence of the substrate and the metal gate on the nonresonant PDE, as they are determined by the reflection coefficients $r_s$ and $r_p$:
\begin{gather}
    \xi_0 = \frac{1}{2}\left(|1-r_p|^2 \cos^2\theta + |1+r_s|^2\right),
    \nonumber
    \\
    \xi_1 = \frac{1}{2}\left(|1-r_p|^2 \cos^2\theta - |1+r_s|^2\right),
    \nonumber
    \\
    \xi_2 = \Re{(1-r_p)(1+\overline{r}_s)} \cos\theta.
    \label{eq:xi}
\end{gather}
\vspace{-6pt}

\begin{table}[H]
\caption{The expansion coefficients of the photocurrent along the strip and the photovoltage between its edges in terms of the Stokes parameters \eqref{eq:Stokes} according to Equation~\eqref{eq:exp_J_U}. The superscripts NR and R denote the nonresonant and resonant contributions, respectively. We also distinguish the contributions from the electric and magnetic parts of the Lorentz force. The quantities $V_B$, $V_{pl}^J$, $V_{pl}^U$, and $\tilde{V}_{pl}^U$ are defined in Equations~\eqref{eq:V_nr} and \eqref{eq:V_r}, and the quantities $\xi_i$ in Equation~\eqref{eq:xi}.} 
	\label{tab:2}
	\small
	\begin{adjustwidth}{-\extralength}{0cm}

    \begin{tabularx}{\fulllength}{cCC}
    \toprule
        \textbf{Coefficients}				& \textbf{Electric} 																								& \textbf{Magnetic} 
        \\
        \midrule
        $\alpha_0^{NR}$ 			& $V_B k_x \xi_1 \sin 2\varphi + V_B k_y \left(\xi_0 + \xi_1 \cos 2\varphi \right)$ 					& $-V_B k_x \xi_1 \sin 2\varphi + V_B  k_y \left(\xi_0 - \xi_1 \cos 2\varphi \right)$ \\
        $\alpha_1^{NR}$ 			& $V_B k_x \xi_0 \sin 2\varphi + V_B k_y \left(\xi_1 + \xi_0 \cos 2\varphi\right)$ 						& $-V_B k_x \xi_0 \sin 2\varphi + V_B  k_y \left(\xi_1 - \xi_0 \cos 2\varphi \right)$ \\
        $\alpha_2^{NR}$ 			& $V_B k_x \xi_2 \cos 2\varphi - V_B k_y \xi_2 \sin 2\varphi$ 											& $-V_B k_x \xi_2 \cos 2\varphi + V_B  k_y  \xi_2 \sin 2\varphi$ \\
          \midrule
        $\beta_0^{NR}$ 				& $V_B k_x \left(\xi_0 - \xi_1 \cos 2\varphi \right) + V_B k_y \xi_1 \sin 2\varphi$ 					& $V_B k_x \left(\xi_0 + \xi_1 \cos 2\varphi \right) - V_B k_y \xi_1 \sin 2\varphi$\\
        $\beta_1^{NR}$ 				& $V_B k_x \left(\xi_1 - \xi_0 \cos 2\varphi \right) + V_B k_y \xi_0 \sin 2\varphi$ 					& $V_B k_x \left(\xi_1 + \xi_0 \cos 2\varphi \right) - V_B k_y \xi_0 \sin 2\varphi$\\
        $\beta_2^{NR}$ 				& $V_B k_x \xi_2 \sin 2\varphi + V_B k_y \xi_2 \cos 2\varphi$ 											& $-V_B k_x \xi_2 \sin 2\varphi - V_B k_y \xi_2 \cos 2\varphi$ \\
       \midrule
        $\alpha_0^{R}$ 				& $-V_{pl}^J k_x \xi_1 \sin 2\varphi$ 																	& $V_{pl}^J k_x \xi_1 \sin 2\varphi + V_{pl}^J k_y \left( \xi_1 \cos 2\varphi - \xi_0 \right)$ \\
        $\alpha_1^{R}$ 				& $-V_{pl}^J k_x \xi_0 \sin 2\varphi$ 																	& $V_{pl}^J k_x \xi_0 \sin 2\varphi + V_{pl}^J k_y \left( \xi_0 \cos 2\varphi - \xi_1 \right)$ \\
        $\alpha_2^{R}$ 				& $-V_{pl}^J k_x \xi_2 \cos 2\varphi$ 																	& $V_{pl}^J k_x \xi_2 \cos 2\varphi - V_{pl}^J k_y \xi_2 \sin 2\varphi$ \\
        \midrule
        $\beta_0^{R}$ 				& $-\tilde{V}_{pl}^U k_x \left(\xi_0 - \xi_1 \cos 2\varphi \right) - V_{pl}^U k_y \xi_1 \sin 2\varphi$ 	& $0$ \\
        $\beta_1^{R}$ 				& $-\tilde{V}_{pl}^U k_x \left(\xi_1 - \xi_0 \cos 2\varphi \right) - V_{pl}^U k_y \xi_0 \sin 2\varphi$ 	& $0$ \\
        $\beta_2^{R}$ 				& $-\tilde{V}_{pl}^U k_x \xi_2 \sin 2\varphi - V_{pl}^U k_y \xi_2 \cos 2\varphi$ 						& $0$ \\
        \bottomrule
    \end{tabularx}
	\end{adjustwidth}
\end{table}

The nonresonant PDE is characterized by the quantity $V_B$, defined as
\begin{equation}
    V_B = \frac{1}{4}\Re{\frac{\sigma(\omega)}{n_s e \omega} W} \xrightarrow{\omega \gg \gamma} \frac{1}{4}\frac{e \gamma W}{m \omega^3}.
    \label{eq:V_nr}
\end{equation}
Note that while the classical expression for the PDE photocurrent is inversely proportional to the square of the excitation frequency \citep{Ivchenko2012}, the presence of the dielectric substrate and the metal gate modifies this behavior. According to Equations~\eqref{eq:r_coefficients} and \eqref{eq:xi}, all coefficients $\xi_i$ scale $\propto \omega^2$ in the fully screened limit. As a result, the nonresonant photocurrent approaches a constant asymptotic value in the high-frequency limit ($\omega \gg \gamma$).

The resonant drag effect is characterized by three key quantities:
\begin{gather}
    V_{pl}^{J} = \frac{1}{2}\Re{\frac{\sigma(\omega)}{n_s e \omega} \frac{1}{q_x}\tan\left(\frac{q_x W}{2}\right)},
    \qquad
    V_{pl}^{U} = \frac{1}{2}\Re{\frac{\overline{\sigma}(\omega)}{n_s e \omega} \frac{1}{q_x}\tan\left(\frac{q_x W}{2}\right)},
    \nonumber
    \\
    \tilde{V}_{pl}^U = V_B \left( \Re{\frac{4 \tan\left(\frac{q_x W}{2} \right) }{q_x W}}
    +
    \frac{2 \Im{\cos q_x W}\left|q_x\right|^2}{\Im{q_x^2} \left|\sin q_x W\right|^2} \right).
    \label{eq:V_r}
\end{gather}
Note that the quantities $V_{pl}^{J}$ and $V_{pl}^{U}$ contain only the poles associated with $\cos (q_xW/2)$ in the denominator. Thus, they describe contributions solely from bright plasmons. At the same time, both dark and bright plasmon modes manifest themselves in $\tilde{V}_{pl}^U$. In the low-damping limit, these quantities reduce to
\begin{gather}
    V_{pl}^{J} = \frac{1}{2}\frac{e\gamma W}{m \omega^3} \frac{3\sinc q_x'W - 1}{4\cos^2\frac{q_x'W}{2} + (q_x''W)^2},
    \qquad
    V_{pl}^{U} = \frac{1}{2}\frac{e\gamma W}{m \omega^3} \frac{\sinc q_x'W + 1}{4\cos^2\frac{q_x'W}{2} + \left(q_x'' W\right)^2},
    \nonumber
    \\
    \tilde{V}_{pl}^U = \frac{1}{4}\frac{e\gamma W}{m \omega^3} \frac{\left(4 - 4\cos q_x'W -\left(q_x' W\right)^2\right) \sinc q_x' W}{\sin^2 q_x' W + \left(q_x'' W\right)^2},
    \label{eq:V_r_hq}
\end{gather}
where $\sinc z = \sin z / z$. As can be seen from these expressions, $V_{pl}^{J}$ and $V_{pl}^{U}$ exhibit standard resonant behavior. However, the quantity $\tilde{V}_{pl}^U$ features an antiresonant profile, which arises from the simultaneous presence of a pole and a vanishing numerator at the plasma frequencies. This quantity characterizes the contribution of the transverse wavevector component to the photovoltage. As indicated in Table~\ref{tab:2}, this contribution is determined by the electric component of the Lorentz force. Physically, it stems from the real part of the product of the induced concentration deviation (zeroth-order in $k_\parallel$, see Table~\ref{tab:1}) and the transverse component of the induced electric field (proportional to $k_x$). A phase difference of $\pi/2$ between their amplitudes in the vicinity of the plasma resonance frequency causes the numerator to vanish. The antiresonance peaks occur at frequencies $\omega_n \pm \gamma/2$, with a characteristic linewidth of approximately $\sqrt{3}\gamma$.

The dependence of the resonant response on the propagation direction becomes particularly clear when the electric and magnetic contributions in Table~\ref{tab:2} are combined. In the photocurrent, all terms proportional to $k_x$ cancel, leaving a resonant contribution determined solely by $k_y$. Since $V_{pl}^J$ contains poles associated only with bright plasmons, the resonant photocurrent is governed exclusively by bright modes and requires a nonzero component of the incident wavevector along the strip. In contrast, the resonant photovoltage contains two distinct contributions: the term proportional to $k_y V_{pl}^U$, which describes the conventional resonances of bright plasmons, and the term proportional to $k_x\tilde{V}_{pl}^U$, which exhibits antiresonant features associated with both bright and dark modes. Thus, the propagation direction determines the relative weight of the resonant and antiresonant contributions to the photovoltage.

The different scaling laws of the resonant and antiresonant responses originate from the distinct frequency dependence of their respective expressions. In the weak-damping limit, the numerators of $V_{pl}^{J}$ and $V_{pl}^{U}$ remain finite at a bright-plasmon resonance, whereas their denominators are determined by $(q_x''W)^2$. Consequently, the corresponding enhancement factors scale as $1/(q_x''W)^2$. In contrast, the numerator of $\widetilde{V}_{pl}^{U}$ vanishes at the plasmon resonance and increases linearly with the frequency detuning. This reduces the scaling of the antiresonance maxima to $1/(q_x''W)$, as follows directly from Equation~\eqref{eq:V_r_hq}.

\begin{figure}[H]
	\begin{adjustwidth}{-\extralength}{0cm}
		\includegraphics[width=\linewidth]{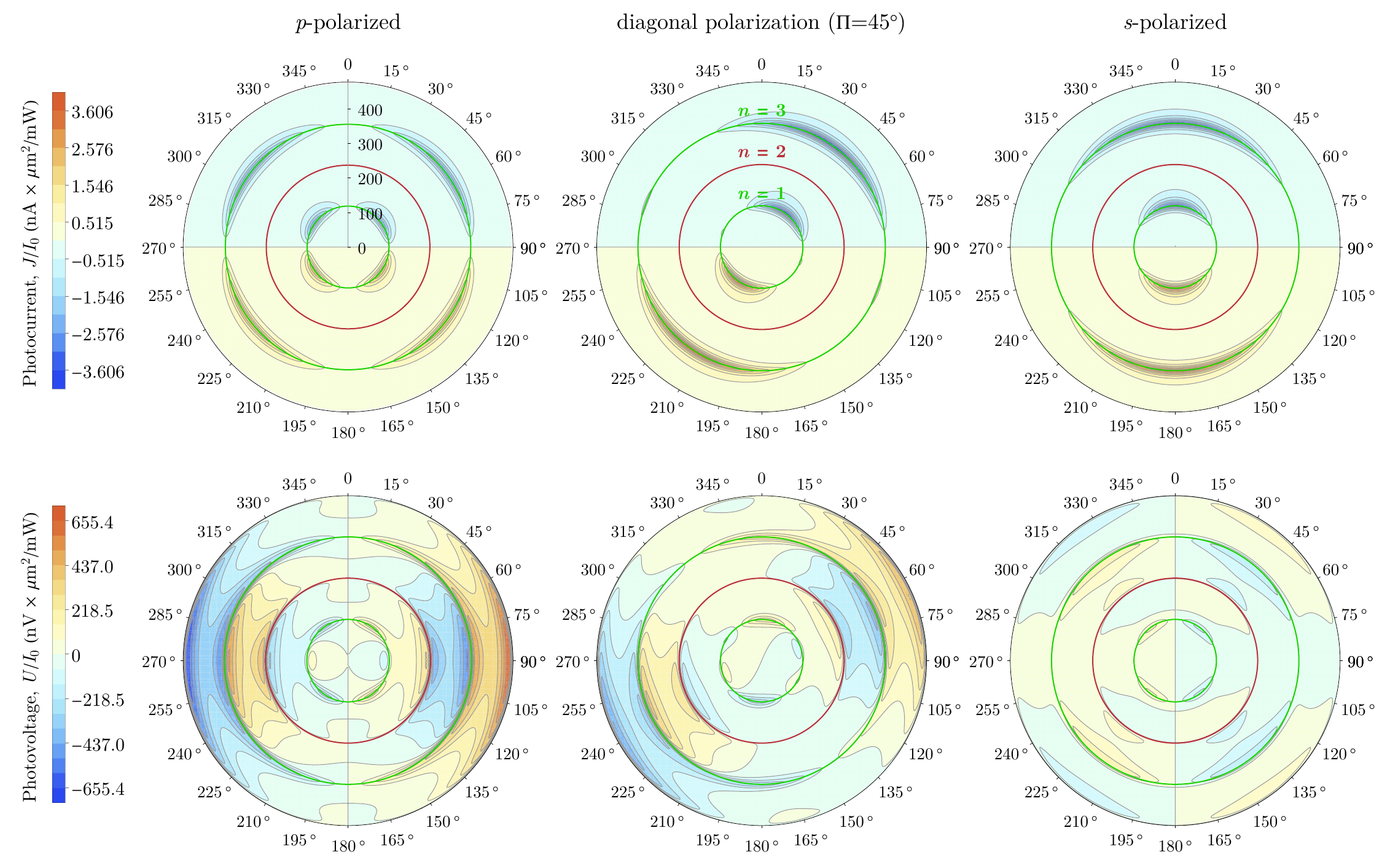}
	\end{adjustwidth}
	\caption{
		Dependence of the photocurrent $J$ (upper panel) and photovoltage $U$ (lower panel) per unit intensity $I_0$ of the incident wave on the frequency $\omega/2\pi$ (radial axis) and the azimuthal angle $\varphi$. The dependencies are shown for $s-$, $p-$, and diagonally $(\Pi = 45^\circ)$ polarized waves with an incidence angle of $\theta = \pi/4$. Solid circles correspond to the dispersion of bright (green) and dark (red) plasmons. The calculations are performed for a strip of width $W=10$ $\upmu$m lying on a dielectric substrate of thickness $d=500$ nm and permittivity $\varepsilon=12.7$. The effective electron mass is $m = 0.067m_0$, where $m_0$ is the free-electron mass, the 2D electron density is $n_s = 3\times 10^{11}$ cm$^{-2}$, and the relaxation rate is $\gamma = 1.5\times10^{11}$ s$^{-1}$. These parameters are typical for GaAs/AlGaAs-based heterostructures, yielding $\omega_1/2\pi = 118$ GHz for the fundamental bright plasmon mode.
	}
	\label{fig:2}
\end{figure}

\begin{figure}[H]
	 \begin{adjustwidth}{-\extralength}{0cm}
	 \centering
	 \subfloat[\centering]{\includegraphics[width=7.0cm]{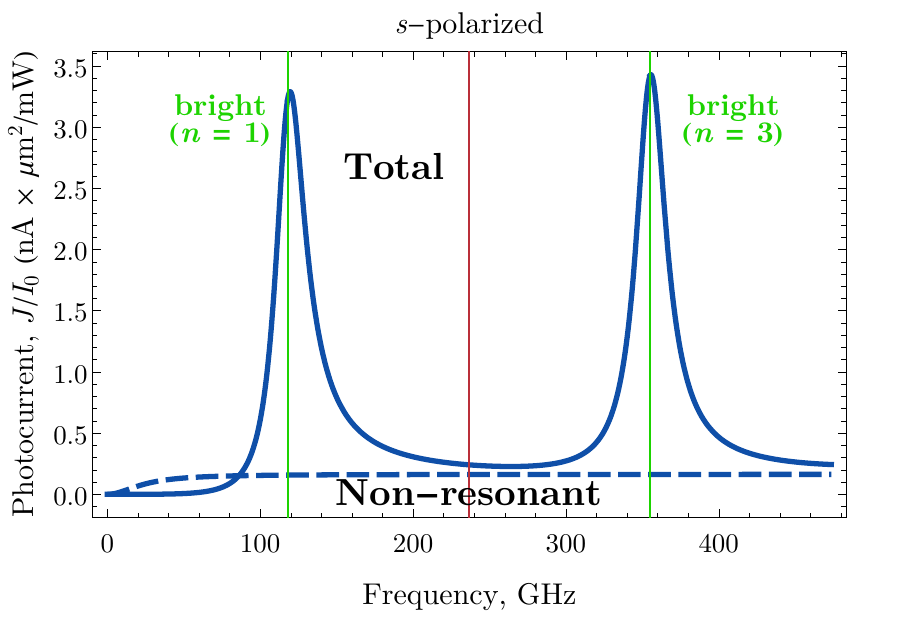}}
	 \hfil
	 \subfloat[\centering]{\includegraphics[width=7.0cm]{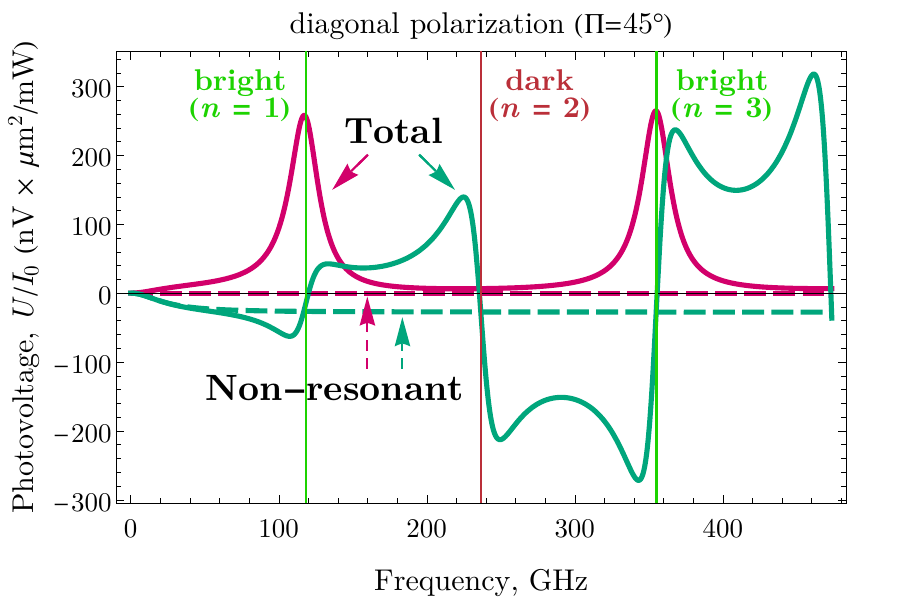}}
	 \end{adjustwidth}
	\caption{(\textbf{a}) Dependence of the photocurrent $J$ per unit intensity $I_0$ on the frequency of an $s$-polarized wave at longitudinal incidence ($\varphi=180^\circ$). (\textbf{b}) Dependence of the photovoltage $U$ per unit intensity $I_0$ on the frequency of the incident wave with diagonal polarization ($\Pi=45^\circ$) at longitudinal ($\varphi=0^\circ$, pink curve) and transverse ($\varphi=90^\circ$, green curve) incidence. Solid and dashed lines show the total and nonresonant photovoltage, respectively. In both panels, vertical lines correspond to the frequencies of bright (green) and dark (red) plasmons given by Equation~\eqref{eq:frequency}. The parameters used are identical to those in Figure~\ref{fig:2}.}
	\label{fig:3}
\end{figure}

Figure~\ref{fig:2} (upper panel) shows a polar diagram showing the dependence of the photocurrent normalized to the incident wave intensity $I_0 = c|E_0|^2 / 8\pi$ as a function of the frequency (radial axis) and the azimuthal angle $\varphi$ of the tangential wavevector component relative to the strip edge (azimuthal axis) for selected polarizations. Let us discuss, for example, the case of a $p$-polarized incident wave, for which the tangential components of the wavevector and the electric field are collinear. At longitudinal incidence ($\varphi=0$) plasmons are not excited, and the current is determined solely by the nonresonant contribution. As the azimuthal angle varies, two factors compete. On the one hand, the component of the electric field perpendicular to the strip edges increases, which enhances plasmon excitation and makes the resonant contribution dominant. On the other hand, for transverse incidence ($\varphi=\pi/2$), the dragged current vanishes completely, regardless of the polarization. For an $s$-polarized wave, both factors reach their maxima at longitudinal incidence and monotonically decrease as the azimuthal angle changes. At intermediate polarization angles, the number of peaks at the plasma frequency smoothly transitions from two to four. Figure~\ref{fig:3}a illustrates the exact magnitude of this plasmonic enhancement.

The dependence of the photovoltage on the incidence direction and radiation polarization is even more pronounced, as shown in the lower panel of Figure~\ref{fig:2}. For instance, in the case of diagonal polarization, plasmons manifest as standard resonances at longitudinal incidence and as sharp antiresonances at transverse incidence, as highlighted in Figure~\ref{fig:3}b.

It is also useful to estimate the range of validity of the fully screened approximation for the parameters used in Figures \ref{fig:2} and \ref{fig:3}. Approximating the transverse wavevector near the $n$-th plasmon resonance as $|q_x|\simeq q_n=n\pi/W$, we obtain $q_nd\simeq 0.157n$. Thus, $q_nd$ is approximately 0.16, 0.31, and 0.47 for the first three modes, respectively. This indicates that the accuracy of the fully screened approximation gradually decreases with increasing mode index. In particular, finite-gate-distance corrections may become non-negligible for higher-order modes.

%%%%%%%%%%%%%%%%%%%%%%%%%%%%%%%%%%%%%%%%%%
\section{Discussion and Conclusions \label{sec:discussion}}

In summary, we have investigated the plasmon-enhanced photon drag effect in gated 2DESs and demonstrated that the excitation of plasma oscillations significantly enhances the effect. To quantify this resonant enhancement, it is sufficient to evaluate the ratios $V_{pl}^U / V_B$ and $-V_{pl}^J / V_B$, which are identical and equal to $8(v_{pl}/W\gamma)^2$ at the excitation frequencies $\omega_n$ of bright plasmons ($n = 1,3,...$). Thus, the primary enhancement parameter is $\eta$, defined as the ratio of the plasmon mean free path $2v_{pl} \gamma^{-1}$ to the strip width. Using the definition of the plasmon velocity $v_{pl}$, one can express $\eta$ explicitly in terms of the system parameters as $\eta = \sqrt{16\pi d n_s e^2/(\varepsilon m \gamma^2 W^2)}$. As a result, the enhancement of the drag photocurrent scales as $\eta^2$, a feature characteristic of the fully screened limit, as it is also observed in other quadratic nonlinear effects \citep{Dyakonov1996}. Conversely, the antiresonance maxima are enhanced more weakly, being proportional only to the first power of $\eta$, since $\tilde{V}_{pl}^U/V_B = \pm(\pi^2 n^2 - 8) \eta / (2\pi n)$ and $\mp\pi n \eta / 2$ at the frequencies $\omega_n \pm \gamma/2$ for odd and even values of $n$, respectively.

Since the plasmon enhancement is governed by the ratio of the plasmon mean free path to the strip width, the only way to increase the enhancement without changing the plasma resonance frequency is to reduce the momentum relaxation rate $\gamma$. It is instructive to examine how the absolute values of the current and voltage at the plasmon resonance frequencies depend on the momentum relaxation rate. The nonresonant current $\propto \sigma(0)V_B$ is independent of the momentum relaxation time, since $\sigma(0) \propto 1/\gamma$ and $V_B \propto \gamma$. Consequently, the absolute value of the current at resonance scales as $1/\gamma^2$. The nonresonant voltage is proportional to $V_B \propto \gamma$. At the resonance peaks, the enhancement factor scales as $\eta^2 \propto 1/\gamma^2$, resulting in a resonant voltage that scales as $1/\gamma$. In contrast, the photovoltage at the antiresonance extrema is enhanced only by a factor proportional to $\eta$, and, consequently, the absolute value of the voltage becomes independent of the momentum relaxation time.

The scaling laws derived above describe the low-damping regime, in which $\eta\gg1$ and individual plasmon resonances are well resolved. For smaller values of $\eta$, the finite resonance linewidth must be taken into account, and the full expressions \eqref{eq:V_r} should be used instead of the asymptotic scaling laws. Their applicability is also restricted by the fully screened condition $q_n d\ll1$, which becomes progressively less accurate for higher-order modes. Furthermore, for sufficiently clean systems, the electronic mean free path may become comparable to the strip width. In this case, local Ohm's law \eqref{eq:Euler_equation_linear} breaks down, and the spatial dispersion of the conductivity tensor must be taken into account. Addressing this regime requires solving the Boltzmann kinetic equation, for which boundary scattering mechanisms become crucial.

It is also instructive to estimate the absolute values of the photocurrent and photovoltage at the plasma frequencies. For an intensity of $I_0 = 3\times10^{-2}$ mW/$\upmu $m$^2$, which corresponds to a total radiation power of $30$ mW incident on a sample of area \mbox{$10 \times 100$ $\upmu$m$^2$}, the calculations presented in Figure~\ref{fig:3} yield a photocurrent of $\sim$0.1 nA and a photovoltage of $\sim$10 nV. These estimates correspond to current and voltage responsivities of approximately $3 \times 10^{-9}\,\mathrm{A/W}$ and $3 \times 10^{-7}\,\mathrm{V/W}$, respectively. The predicted nA- and nV-scale signals may be measurable using low-noise readout and lock-in detection \cite{Stachel2014,Delgado2022,Guo2023}. Although the absolute values are relatively small, the overall response of the system can be enhanced by considering a grating of strips. When the separation between adjacent strips exceeds their width, their plasmonic modes decouple. In this regime, the net current scales linearly with the number of strips. For photocurrent detection, the strips should be connected in parallel, whereas for photovoltage measurements, they should be connected via thin transverse contacts to prevent current leakage.

Finally, we emphasize that although a nearby gate enables a fully analytical description of the linear response, it simultaneously suppresses the overall response of the system. This suppression stems from destructive interference between the incident and reflected waves, as manifested by the factors $1 + r_s$ and $1 - r_p$ within the quantities $\xi_i$. These terms scale with the small parameter $(\omega d / c)^2$, which is on the order of $10^{-6}$ at subterahertz frequencies ($\sim$100~GHz) for the parameters used in Figure~\ref{fig:3}. In the distant-gate limit (or in an ungated system), nearly all incident radiation is transmitted ($r_s \approx r_p \approx 0$), which boosts the nonresonant response alone to a current of $\sim$1~$\upmu$A. One can expect that the plasmonic enhancement in an ungated system will still scale with the square of the mean free path. However, unscreened plasmons obey a square-root rather than an acoustic dispersion law. Consequently, their group velocity and mean free path are inversely proportional to the square root of the plasmon wavevector, meaning the photon drag effect enhancement will weaken for higher-order size-quantized plasmon modes.

%%%%%%%%%%%%%%%%%%%%%%%%%%%%%%%%%%%%%%%%%%
\vspace{6pt} 

%%%%%%%%%%%%%%%%%%%%%%%%%%%%%%%%%%%%%%%%%%
%% optional
%\supplementary{The following supporting information can be downloaded at \linksupplementary{s1}, Figure S1: title; Table S1: title; Video S1: title.}

% \supplementary{The following supporting information can be downloaded at \linksupplementary{s1}, Figure S1: title; Table S1: title; Video S1: title. A supporting video article is available at doi: link.}

% Only used for preprtints:
% \supplementary{The following supporting information can be downloaded at the website of this paper posted on \href{https://www.preprints.org/}{Preprints.org}.}

% \supplementary{The following supporting information can be downloaded at \linksupplementary{s1}, Figure S1: title; Table S1: title; Video S1: title.\vspace{6pt}\\
%\begin{tabularx}{\textwidth}{lll}
%\toprule
%\textbf{Name} & \textbf{Type} & \textbf{Description} \\
%\midrule
%S1 & Python script (.py) & Script of python source code used in XX \\
%S2 & Text (.txt) & Script of modelling code used to make Figure X \\
%S3 & Text (.txt) & Raw data from experiment X \\
%S4 & Video (.mp4) & Video demonstrating the hardware in use \\
%\bottomrule
%\end{tabularx}
%}

%%%%%%%%%%%%%%%%%%%%%%%%%%%%%%%%%%%%%%%%%%
\funding{This research was funded by the Russian Science Foundation under grant number 25-22-00450.}

\acknowledgments{We are grateful to S.A. Andreeva, I.V. Andreev, M.V. Durnev, and S.A. Tarasenko for valuable discussions.}

%%%%%%%%%%%%%%%%%%%%%%%%%%%%%%%%%%%%%%%%%%
%% Optional
\appendixstart
\appendix

\section[\appendixname~\thesection]{\label{app:A}The External Electromagnetic Field}

Here, we derive the expression for the electromagnetic field acting on the 2DES, including the external monochromatic incident wave and its reflection from the dielectric and metal. According to Maxwell's equations, we have:
\begin{equation}
    \text{rot}\,\bm{\mathcal{E}}^{ext}(\bm{r},z,t) = -\frac{1}{c}\partial_t\bm{\mathcal{B}}^{ext}(\bm{r},z,t),
    \qquad
    \text{rot}\,\bm{\mathcal{B}}^{ext}(\bm{r},z,t) = \frac{\varepsilon(z)}{c} \partial_t \bm{\mathcal{E}}^{ext}(\bm{r},z,t).
    \nonumber
\end{equation}
They can be reduced to an equation for the electric field alone:
\begin{equation}
    \left[\text{grad}\,\text{div} - \Delta + \frac{\varepsilon(z)}{c^2} \partial_{tt}\right]\mathcal{E}^{ext}(\bm{r},z,t) = 0.
    \label{eq:Helmholtz}
\end{equation}
Since the system is heterogeneous only along the $z$-direction, we can find the field as
\begin{equation}
    \bm{\mathcal{E}}^{ext}(\bm{r},z,t) = \frac{1}{2}\bm{\mathcal{E}}^{ext}(z) e^{i\bm{k}_{||}\bm{r} - i\omega t} + c.c.
    \nonumber
\end{equation}
where $\bm{\mathcal{E}}^{ext}(z)$ is a complex function and $\omega$ is the frequency. Below, we derive the explicit expression for $\bm{\mathcal{E}}^{ext}$. In this case, the equation can be written in the following form
\begin{equation}
    \begin{pmatrix}
        -\bm{k}_{||}\otimes\bm{k}_{||} - \left(-k_{||}^2 + \partial_{zz} + \varepsilon(z)\frac{\omega^2}{c^2}\right) I & i\bm{k}_{||}\partial_z
        \\
        i\bm{k}_{||}^T \partial_{z} & k_{||}^2 - \varepsilon(z)\frac{\omega^2}{c^2}
    \end{pmatrix}
    \cdot
    \begin{pmatrix}
        \bm{\mathcal{E}}_{||}^{ext}(z)
        \\
        \mathcal{E}_{z}^{ext}(z)
    \end{pmatrix}
    = 0,
    \nonumber
\end{equation}
where $\otimes$ is a tensor product. The third equation establishes the relation between the $z$-components and the others:
\begin{equation}
    \mathcal{E}_z^{ext}  = i\frac{\bm{k}_{||} \cdot \partial_{z} \bm{\mathcal{E}}_{||}^{ext}(z)}{\varepsilon(z)\frac{\omega^2}{c^2} - k_{||}^2}.
    \nonumber
\end{equation}
It allows us to derive the equation for the tangential component of the electric field:
\begin{equation}
    \left[\partial_{z} \left( I - \frac{\bm{k}_{||}\otimes\bm{k}_{||}}{k_{||}^2 - \varepsilon(z)\frac{\omega^2}{c^2}}\right) \partial_{z} - \left(k_{||}^2 - \varepsilon(z)\frac{\omega^2}{c^2}\right) I + 
    \bm{k}_{||}\otimes\bm{k}_{||}\right]
    \bm{\mathcal{E}}_{||}^{ext}(z) = 0.
    \nonumber
\end{equation}
The nondiagonal elements of the resulting differential operator appear only in the matrix $\bm{k}_{||} \otimes \bm{k}_{||}$. Consequently, it is sufficient to diagonalize it with the orthogonal transformation~$S$:
\begin{equation}
    S = \frac{1}{k_{||}}
    \begin{pmatrix}
        k_x & k_y\\
        -k_y & k_x
    \end{pmatrix}
    ,
    \quad
    S^{-1} = S^{T},
    \nonumber
\end{equation}
to make the entire differential operator diagonal. For the transformed electric field, we have the following equation:
\begin{equation}
    \begin{pmatrix}
        \partial_{z} \frac{\varepsilon(z)\frac{\omega^2}{c^2}}{\varepsilon(z)\frac{\omega^2}{c^2} - k_{||}^2} \partial_{z} + \varepsilon(z)\frac{\omega^2}{c^2} & 0
        \\
        0 & \partial_{zz} + \varepsilon(z)\frac{\omega^2}{c^2} - k_{||}^2
    \end{pmatrix}
    \cdot
    S\bm{\mathcal{E}}_{||}^{ext}(z) = 0.
    \label{eq:SE}
\end{equation}
The first and second components of the field $S\bm{\mathcal{E}}_{||}^{ext}(z)$ are parallel and perpendicular to the tangential projection of the wavevector $\bm{k}_{||}$, respectively. To find the solution, we consider two different regions $z > 0$ and $0 > z \ge -d$ separately, where the system has a simple form:
\begin{align}
    z > 0:& \quad \left(\partial_{zz} + k_z^2\right)S\bm{\mathcal{E}}_{||}^{ext}(z) = 0,
    \\
    0 > z \ge -d:& \quad \left(\partial_{zz} + K_z^2\right)S\bm{\mathcal{E}}_{||}^{ext}(z) = 0,
    \nonumber
\end{align}
Here we introduce $K_z$ as the $z$-component of the wavevector of plane waves in the dielectric substrate:
\begin{equation}
    K_z = \sqrt{\varepsilon\frac{\omega^2}{c^2} - k_{||}^2} = \frac{\omega}{c}\sqrt{\varepsilon - \sin^2\theta}.
    \nonumber
\end{equation}
In the vacuum, we find a solution that corresponds to the superposition of the incident and reflected waves. In the metal plane, the tangential electric field is zero. Taking this into account, we can write the solution in the following form:
\begin{align}
    z > 0:& \quad S\bm{\mathcal{E}}_{||}^{ext}(z) = S\bm{\mathcal{E}}_{||}^{inc} e^{i k_z z} + S\bm{\mathcal{E}}_{||}^{ref} e^{-i k_z z},
    \nonumber
    \\
    0 > z \ge -d:& \quad S\bm{\mathcal{E}}_{||}^{ext}(z) = S\bm{\mathcal{E}}_{||}^{sub}\sin K_z(z + d),
\end{align}
where $\bm{\mathcal{E}}^{inc}_{||}$, $\bm{\mathcal{E}}^{ref}_{||}$, and $\bm{\mathcal{E}}^{sub}_{||}$ are the field amplitudes, with the latter two to be determined from the boundary conditions. To derive them, we consider the tangential electric field in the vicinity of the plane $z = 0$ where it has to satisfy two conditions. First, it is continuous according to Maxwell's equations. Second, its derivative has a jump that can be found by integrating Equation~\eqref{eq:SE} between $z = -0$ and $z = +0$:
\begin{equation}
    \begin{pmatrix}
        \frac{\omega^2}{k_z^2c^2} & 0
        \\
        0 & 1
    \end{pmatrix}
    \partial_{z} S\bm{\mathcal{E}}_{||}^{ext}(z)\Big|_{z = +0}
    - 
    \begin{pmatrix}
        \frac{\varepsilon\omega^2}{K_z^2c^2} & 0
        \\
        0 & 1
    \end{pmatrix}
    \partial_{z} S\bm{\mathcal{E}}_{||}^{ext}(z)\Big|_{z = -0} = 0
    \nonumber
\end{equation}
This allows us to obtain the amplitudes 
\begin{equation}
    S\bm{\mathcal{E}}_{||}^{ref} = 
    \begin{pmatrix}
        -r_p & 0
        \\
        0 & r_s
    \end{pmatrix}
    S\bm{\mathcal{E}}_{||}^{inc},
    \qquad
    S\bm{\mathcal{E}}_{||}^{sub} = \frac{1}{\sin K_z d}
    \begin{pmatrix}
        1 - r_p & 0
        \\
        0 & 1 + r_s
    \end{pmatrix}
    S\bm{\mathcal{E}}_{||}^{inc},
\end{equation}
which we write using the amplitude reflection coefficients $r_s$ and $r_p$
\begin{equation}
    r_p = -\frac{i + \varepsilon \frac{k_z}{K_z}\cot K_z d}{i - \varepsilon \frac{k_z}{K_z}\cot K_z d}, 
    \quad
    r_s = \frac{i \frac{k_z}{K_z} + \cot K_z d}{i \frac{k_z}{K_z} - \cot K_z d}.
\end{equation}
Expanding $r_s$ and $r_p$ up to second order in the parameter $\omega d/c$ we have
\begin{equation}
    r_p = 1 + 2 i \frac{K_z^2}{\varepsilon k_z}d - 2\frac{K_z^4}{\varepsilon^2 k_z^2}d^2 + ...,
    \qquad
    r_s = -1 - 2 i k_z d + 2 k_z^2 d^2 + ...
\end{equation}
Neglecting the second-order term $2K_z^4 d^2/k_z^2$ in comparison with the first-order term $2K_z^2 d /k_z$ defines the range of validity $\cos\theta \gg (\varepsilon-1)\omega d/(\varepsilon c)$. From the expansion for $r_s$, the applicability condition is $k_z d \ll 1$, which is automatically satisfied when $\omega d/c \ll 1$. Under this condition, the reflection coefficients in the fully screened limit reduce to \mbox{Equation~\eqref{eq:r_coefficients}.}

\section[\appendixname~\thesection]{\label{app:B}Stokes Parameters}

We need to write the expansion of a quadratic response of the form $A = \frac{1}{2}\int_{0}^{W}$ $\Re{\overline{a}(x)b(x)} dx$ in terms of the Stokes parameters \eqref{eq:Stokes} as $\alpha_i S_i$, where $a(x)$ and $b(x)$ are some functions linear in the amplitude $\bm{E}^{ext}_0$. In the linear approximation with respect to the wavevector $(k_x,k_y)$, we can explicitly write $a(x) = \left(a^{[0]}_{i}(x) + a^{[1]}_{ij}(x) k_{j}\right)E^{ext}_{0i}$ and $b(x) = \left(b^{[0]}_{i}(x) + b^{[1]}_{ij}(x) k_{j}\right)E^{ext}_{0i}$. Then, to linear order in the wavevector, we have
\begin{equation}
    A =  \frac{1}{2}\int\limits_{0}^{W}\text{Re}\left[
    \left(\overline{a}^{[0]}_{i}(x) b^{[1]}_{jl}(x) + \overline{a}^{[1]}_{i l}(x) b^{[0]}_{j}(x)\right) k_l \overline{E}^{ext}_{0i} E^{ext}_{0j}
    \right] dx.
\end{equation}
Here, terms of zeroth order in the wavevector are absent, since they are equal to zero (no photocurrent is generated by photon drag at normal incidence of a plane wave). We rewrite the resulting expression as $A = \frac{1}{2} M_{ij}\overline{E}^{ext}_{0i} E^{ext}_{0j}$, where the matrix $M$ is
\begin{equation}
    M_{ij} = \frac{1}{2}k_l\int\limits_{0}^{W} \left(\overline{a}^{[0]}_{i}(x) b^{[1]}_{jl}(x) + \overline{a}^{[1]}_{i l}(x) b^{[0]}_{j}(x) + a^{[0]}_{j}(x) \overline{b}^{[1]}_{il}(x) + a^{[1]}_{j l}(x) \overline{b}^{[0]}_{i}(x)\right) dx
\end{equation}
and is Hermitian.

The next step is to transform the quantities $E^{ext}_{0x}$ and $E^{ext}_{0y}$ to the polarization components of the electric field $E_0^p$ and $E_0^s$. According to the definition from \eqref{eq:Eext_0}, we obtain the transformation $T$
\begin{gather}
    T = 
    \begin{pmatrix}
        \sin\varphi & \cos\varphi
        \\
        \cos\varphi & -\sin\varphi
    \end{pmatrix}
    \begin{pmatrix}
        (1 - r_p)\cos\theta & 0
        \\
        0 & 1 + r_s
    \end{pmatrix},
\end{gather}
establishing the relation $E^{ext}_{0i} = T_{i\alpha} E_0^\alpha$, where summation over the indices $\alpha = s, p$ is implied. In this case, we have $A = \frac{1}{2} M_{ij} \overline{T}_{i \alpha} T_{j \beta} \overline{E}^\alpha_0 E_0^\beta$.

To proceed further, we introduce a space with the scalar product $\langle M_1|M_2 \rangle = \frac{1}{2} \Tr{M_1^{+} M_2}$ for arbitrary complex-valued $2 \times 2$ matrices $M_1$ and $M_2$. The symbol ``+'' denotes, as usual, Hermitian conjugation, i.e., complex conjugation and transposition. Then the quantity $A$ can be written as $A = \langle \overline{M}|\overline{T}\overset{\approx}{E} T^T \rangle$, where we have introduced the notation $\overset{\approx}{E}_{\alpha\beta} = \overline{E}^0_\alpha E^0_\beta$. The identity matrix $I$ and the Pauli matrices $\sigma_i$ ($i=1,2,3$) form a basis in the space of all complex-valued $2 \times 2$ matrices. This basis is orthonormal with respect to the chosen scalar product. However, for the following derivation, it is convenient to transform it to the basis $e_0 = I$, $e_1 = \sigma_3$, $e_2 = \sigma_1$, and $e_3 = -\sigma_2$. This basis is still orthonormal; using it, we can readily rewrite the definition of the Stokes parameters as $S_i = 2 \langle e_i|\overset{\approx}{E}\rangle$, which reduce to Equation~\eqref{eq:Stokes} in the case of linear polarization.

Using the fact that in an orthonormal basis the identity operator is constructed as $|e_i \rangle \langle e_i|$, we can rewrite the desired quantity as $A = \langle \overline{M}|e_i \rangle \langle e_i|\overline{T}\overset{\approx}{E} T^T \rangle$. Next, we perform a rearrangement inside the second factor $\langle e_i|\overline{T}\overset{\approx}{E} T^T \rangle = \langle T^T e_i \overline{T}|\overset{\approx}{E}\rangle$, where we use the trace property $\Tr{M_1 M_2} = Tr[M_2 M_1]$. Finally, using once again the decomposition through the identity operator and another rearrangement, we obtain
\begin{equation}
    A = \frac{1}{2}\langle \overline{M}|e_i \rangle \Xi_{ij} S_j,
\end{equation}
where $\Xi_{ij} = \langle e_i\overline{T} | \overline{T}e_j \rangle$.

Let us consider in more detail the structure of the matrix $\Xi$. Note that the matrix $T$ is a composition of two transformations $T = O D$, such that
\begin{equation}
    O = \sin\varphi \, e_1 + \cos\varphi \, e_2,
    \qquad
    D = (1 - r_p)\cos\theta\frac{e_0 + e_1}{2} + (1 + r_s)\frac{e_0 - e_1}{2}.
\end{equation}
Using this decomposition and rearrangement in the scalar product, we arrive at
\begin{equation}
    \Xi_{ij} = \langle O e_i O | \overline{D} e_j D \rangle
\end{equation}
Calculating explicitly, we obtain the expansion of the vectors
\begin{align}
    &| O e_0 O \rangle = |e_0\rangle,   & |\overline{D} e_0 D \rangle = \xi_0 |e_0\rangle +  \xi_1 |e_1\rangle,
    \nonumber
    \\
    &| O e_1 O \rangle = -\cos 2\varphi |e_1\rangle + \sin 2\varphi |e_2\rangle,   &|\overline{D} e_1 D \rangle = \xi_1 |e_0\rangle +  \xi_0 |e_1\rangle,
    \nonumber
    \\
    &| O e_2 O \rangle = \sin 2\varphi |e_1\rangle + \cos 2\varphi |e_2\rangle,   &|\overline{D} e_2 D \rangle = \xi_2 |e_2\rangle -  \xi_3 |e_3\rangle,
    \nonumber
    \\
    &| O e_3 O \rangle = -|e_3\rangle,   &|\overline{D} e_3 D \rangle = \xi_3 |e_2\rangle +  \xi_2 |e_3\rangle.
\end{align}
where $\xi_0$, $\xi_1$, and $\xi_2$ are defined in \eqref{eq:xi}, and $\xi_3$ in the general case is $\Im{(1 - r_p)(1 + \overline{r}_s)} \cos\theta$ and in the fully screened limit is equal to zero due to the imaginary nature of $1 - r_p$ and $1 + r_s$. Ultimately, we obtain
\begin{equation}
    \Xi = 
    \begin{pmatrix}
        \xi_0 & \xi_1 & 0 & 0
        \\
        -\xi_1 \cos 2\varphi & -\xi_0 \cos 2\varphi & \xi_2 \sin 2\varphi & \xi_3 \sin 2\varphi
        \\
        \xi_1 \sin 2\varphi & \xi_0 \sin 2\varphi & \xi_2 \cos 2\varphi & \xi_3 \cos 2\varphi
        \\
        0  & 0 & \xi_3 & -\xi_2
    \end{pmatrix}.
\end{equation}

%%%%%%%%%%%%%%%%%%%%%%%%%%%%%%%%%%%%%%%%%%
\isPreprints{}{% This command is only used for ``preprints''.
\begin{adjustwidth}{-\extralength}{0cm}
} % If the paper is ``preprints'', please uncomment this parenthesis.

\reftitle{References}

%\bibliography{main}

\begin{thebibliography}{999}

\bibitem[Kasap(2013)]{Kasap2013}
Kasap, S.O.
\newblock {\em Optoelectronics and Photonics: Principles and Practices};
  Pearson: London, UK, 2013.

\bibitem[Eginligil and Yu(2024)]{Eginligil2024}
Eginligil, M.; Yu, T.
\newblock {\em Second-Order Photogalvanic Photocurrents in 2D Materials};
  Springer: Berlin/Heidelberg, Germany, 2024.

\bibitem[Ganichev and Prettl(2006)]{Ganichev2006}
Ganichev, S.D.; Prettl, W.
\newblock {\em Intense Terahertz Excitation of Semiconductors}; 
  Oxford University Press: Oxford, UK, 2006; Volume 2006.

\bibitem[Nabet(2023)]{Nabet2023}
Nabet, B.
\newblock {\em Photodetectors: Materials, Devices and Applications}; Woodhead
  Publishing: Sawston, UK,  2023.

\bibitem[Idrees et~al.(2026{\natexlab{a}})Idrees, Yang, Badshah, and
  Khan]{Idrees2026a}
Idrees, M.; Yang, X.; Badshah, F.; Khan, Z.A.
\newblock Slow-light-enhanced photon drag in a tunneling-coupled quantum-dot
  system.
\newblock {\em Phys. Rev. A} {\bf 2026}, {\em 113},~063709.
\newblock {\url{https://doi.org/10.1103/v9cd-r1ns}}.

\bibitem[Idrees et~al.(2026{\natexlab{b}})Idrees, Hu, Xie, Badshah, Khesro,
  Niu, Li, Awwad, and Ismail]{Idrees2026b}
Idrees, M.; Hu, J.; Xie, Y.; Badshah, F.; Khesro, A.; Niu, Z.X.; Li, H.J.;
  Awwad, F.A.; Ismail, E.A.A.
\newblock Gain-assisted enhanced rotary and lateral photon drags in
  bidirectionally rotating chiral nanostructures.
\newblock {\em Chin. J. Phys.} {\bf 2026}, {\em 99},~25--36.
\newblock {\url{https://doi.org/10.1016/j.cjph.2025.11.026}}.

\bibitem[Idrees et~al.(2025)Idrees, Badshah, Ali, Shehzad, and
  Khan]{Idrees2025}
Idrees, M.; Badshah, F.; Ali, R.; Shehzad, K.; Khan, Z.A.
\newblock Manipulation and control of rotary photon drag in a chiral quantum
  dot molecular system.
\newblock {\em Chin. J. Phys.} {\bf 2025}, {\em 95},~866--876.
\newblock {\url{https://doi.org/10.1016/j.cjph.2025.03.026}}.

\bibitem[Barlow(1958)]{Barlow1958}
Barlow, H.M.
\newblock The Hall effect and its application to microwave power measurement.
\newblock {\em Proc. IRE} {\bf 1958}, {\em 46},~1411--1413.
\newblock {\url{https://doi.org/10.1109/JRPROC.1958.287010}}.

\bibitem[Karch et~al.(2010)Karch, Olbrich, Schmalzbauer, Zoth, Brinsteiner,
  Fehrenbacher, Wurstbauer, Glazov, Tarasenko, Ivchenko, et~al.]{Karch2010}
Karch, J.; Olbrich, P.; Schmalzbauer, M.; Zoth, C.; Brinsteiner, C.;
  Fehrenbacher, M.; Wurstbauer, U.; Glazov, M.M.; Tarasenko, S.A.; Ivchenko,
  E.L.;  et~al.
\newblock Dynamic Hall effect driven by circularly polarized light in a
  graphene layer.
\newblock {\em Phys. Rev. Lett} {\bf 2010}, {\em 105},~227402.
\newblock {\url{https://doi.org/10.1103/PhysRevLett.105.227402}}.

\bibitem[Glazov and Ganichev(2014)]{Glazov2014}
Glazov, M.M.; Ganichev, S.D.
\newblock High frequency electric field induced nonlinear effects in graphene.
\newblock {\em Phys. Rep.} {\bf 2014}, {\em 535},~101.
\newblock {\url{https://doi.org/10.1016/j.physrep.2013.10.003}}.

\bibitem[Dyakonov and Shur(1996)]{Dyakonov1996}
Dyakonov, M.; Shur, M.
\newblock Detection, mixing, and frequency multiplication of terahertz
  radiation by two-dimensional electronic fluid.
\newblock {\em IEEE Trans. Electron Devices} {\bf 1996}, {\em 43},~380.
\newblock {\url{https://doi.org/10.1109/16.485650}}.

\bibitem[Knap et~al.(2002)Knap, Deng, Rumyantsev, L{\"u}, Shur, Saylor, and
  Brunel]{Knap2002}
Knap, W.; Deng, Y.; Rumyantsev, S.; L{\"u}, J.Q.; Shur, M.; Saylor, C.; Brunel,
  L.
\newblock Resonant detection of subterahertz radiation by plasma waves in a
  submicron field-effect transistor.
\newblock {\em Appl. Phys. Lett.} {\bf 2002}, {\em 80},~3433.
\newblock {\url{https://doi.org/10.1063/1.1473685}}.

\bibitem[Muravev and Kukushkin(2012)]{Muravev2012}
Muravev, V.M.; Kukushkin, I.V.
\newblock Plasmonic detector/spectrometer of subterahertz radiation based on
  two-dimensional electron system with embedded defect.
\newblock {\em Appl. Phys. Lett.} {\bf 2012}, {\em 100},~082102.
\newblock {\url{https://doi.org/10.1063/1.3688049}}.

\bibitem[Bandurin et~al.(2018)Bandurin, Svintsov, Gayduchenko, Xu, Principi,
  Moskotin, Tretyakov, Yagodkin, Zhukov, Taniguchi, et~al.]{Bandurin2018}
Bandurin, D.A.; Svintsov, D.; Gayduchenko, I.; Xu, S.G.; Principi, A.;
  Moskotin, M.; Tretyakov, I.; Yagodkin, D.; Zhukov, S.; Taniguchi, T.;  et~al.
\newblock Resonant terahertz detection using graphene plasmons.
\newblock {\em Nat. Commun.} {\bf 2018}, {\em 9},~5392.
\newblock {\url{https://doi.org/10.1038/s41467-018-07848-w}}.

\bibitem[Gorbenko et~al.(2019)Gorbenko, Kachorovskii, and Shur]{Gorbenko2019}
Gorbenko, I.; Kachorovskii, V.Y.; Shur, M.
\newblock Terahertz plasmonic detector controlled by phase asymmetry.
\newblock {\em Opt. Express} {\bf 2019}, {\em 27},~4004--4013.
\newblock {\url{https://doi.org/10.1364/OE.27.004004}}.

\bibitem[Popov(2016)]{Popov2016}
Popov, V.V.
\newblock Polarization-dependent plasmonic photocurrents in two-dimensional
  electron systems.
\newblock {\em Appl. Phys. Lett.} {\bf 2016}, {\em 108}.
\newblock {\url{https://doi.org/10.1063/1.4954948}}.

\bibitem[Svintsov and Devizorova(2025)]{Svintsov2025}
Svintsov, D.; Devizorova, Z.
\newblock Photon Drag at a Junction between a Metal and a 2{D} Semiconductor.
\newblock {\em JETP Lett.} {\bf 2025}, {\em 121},~281--291.
\newblock {\url{https://doi.org/10.1134/S0021364024604688}}.

\bibitem[Moiseenko et~al.(2025)Moiseenko, Svintsov, and
  Devizorova]{Moiseenko2025}
Moiseenko, I.M.; Svintsov, D.A.; Devizorova, Z.A.
\newblock Electromagnetic drag in partly gated 2{D} electron system via highly
  confined screened plasmons.
\newblock {\em JETP Lett.} {\bf 2025}, {\em 122},~743--749.
\newblock {\url{https://doi.org/10.1134/S0021364025609480}}.

\bibitem[Volkov and Mikhailov(1988)]{Volkov1988}
Volkov, V.A.; Mikhailov, S.A.
\newblock Edge magnetoplasmons: low frequency weakly damped excitations in
  inhomogeneous two-dimensional electron systems.
\newblock {\em Sov. Phys. JETP} {\bf 1988}, {\em 67},~1639.

\bibitem[Svintsov(2018)]{Svintsov2018}
Svintsov, D.
\newblock Exact Solution for Driven Oscillations in Plasmonic Field-Effect
  Transistors.
\newblock {\em Phys. Rev. Appl.} {\bf 2018}, {\em 10},~024037.
\newblock {\url{https://doi.org/10.1103/PhysRevApplied.10.024037}}.

\bibitem[Sokolik et~al.(2021)Sokolik, Kotov, and Lozovik]{Sokolik2021}
Sokolik, A.A.; Kotov, O.V.; Lozovik, Y.E.
\newblock Plasmonic modes at inclined edges of anisotropic two-dimensional
  materials.
\newblock {\em Phys. Rev. B} {\bf 2021}, {\em 103},~155402.
\newblock {\url{https://doi.org/10.1103/PhysRevB.103.155402}}.

\bibitem[Margetis(2020)]{Margetis2020}
Margetis, D.
\newblock Edge plasmon-polaritons on isotropic semi-infinite conducting sheets.
\newblock {\em J. Math. Phys.} {\bf 2020}, {\em 61}.
\newblock {\url{https://doi.org/10.1063/1.5128895}}.

\bibitem[Zagorodnev et~al.(2023)Zagorodnev, Zabolotnykh, Rodionov, and
  Volkov]{Zagorodnev2023}
Zagorodnev, I.V.; Zabolotnykh, A.A.; Rodionov, D.A.; Volkov, V.A.
\newblock Two-Dimensional Plasmons in Laterally Confined 2{D} Electron Systems.
\newblock {\em Nanomaterials} {\bf 2023}, {\em 13},~975.
\newblock {\url{https://doi.org/10.3390/nano13060975}}.

\bibitem[Rodionov and Zagorodnev(2025)]{Rodionov2025}
Rodionov, D.A.; Zagorodnev, I.V.
\newblock Reduction of fully screened magnetoplasmons in a laterally confined
  anisotropic two-dimensional electron system to an isotropic one.
\newblock {\em Phys. Rev. B} {\bf 2025}, {\em 112},~075418.
\newblock {\url{https://doi.org/10.1103/z6cw-hxx6}}.

\bibitem[Khisameeva et~al.(2026)Khisameeva, Khudaiberdiev, Moiseenko, Gusikhin,
  Astrakhantseva, Shuvaev, Pimenov, Svintsov, Kukushkin, and
  Muravev]{Khisameeva2026}
Khisameeva, A.R.; Khudaiberdiev, D.A.; Moiseenko, I.M.; Gusikhin, P.A.;
  Astrakhantseva, A.S.; Shuvaev, A.; Pimenov, A.; Svintsov, D.A.; Kukushkin,
  I.V.; Muravev, V.M.
\newblock Anomalous Reflection Phase of Slot Plasmons in an
  $\mathrm{AlGaN}/\mathrm{GaN}$ Plasmonic Crystal.
\newblock {\em Phys. Rev. Lett.} {\bf 2026}, {\em 137},~046901.
\newblock {\url{https://doi.org/10.1103/2cst-5qdr}}.

\bibitem[Fetter(1986)]{Fetter1986}
Fetter, A.L.
\newblock Magnetoplasmons in a two-dimensional electron fluid: Disk geometry.
\newblock {\em Phys. Rev. B} {\bf 1986}, {\em 33},~5221.
\newblock {\url{https://doi.org/10.1103/PhysRevB.33.5221}}.

\bibitem[Gunyaga et~al.(2023)Gunyaga, Durnev, and Tarasenko]{Gunyaga2023}
Gunyaga, A.A.; Durnev, M.V.; Tarasenko, S.A.
\newblock Photocurrents induced by structured light.
\newblock {\em Phys. Rev. B} {\bf 2023}, {\em 108},~115402.
\newblock {\url{https://doi.org/10.1103/PhysRevB.108.115402}}.

\bibitem[Pitaevskii and Lifshitz(2012)]{Pitaevskii2012}
Pitaevskii, L.P.; Lifshitz, E.M.
\newblock {\em Physical Kinetics: Volume 10}; Butterworth-Heinemann: Oxford, UK,  2012;
  Chapter I.5.

\bibitem[Chaplik(1972)]{Chaplik1972}
Chaplik, A.V.
\newblock Possible crystallization of charge carriers in low-density inversion
  layers.
\newblock {\em Sov. Phys. JETP} {\bf 1972}, {\em 35},~395.

\bibitem[Rodionov and Zagorodnev(2023)]{Rodionov2023}
Rodionov, D.A.; Zagorodnev, I.
\newblock Plasmons in a strip with an anisotropic two-dimensional electron gas
  fully screened by a metal gate.
\newblock {\em JETP Lett.} {\bf 2023}, {\em 118},~100.
\newblock {\url{https://doi.org/10.1134/S0021364023601811}}.

\bibitem[Ivchenko(2012)]{Ivchenko2012}
Ivchenko, E.L.
\newblock Photoinduced currents in graphene and carbon nanotubes.
\newblock {\em Phys. Status Solidi B} {\bf 2012}, {\em 249},~2538.
\newblock {\url{https://doi.org/10.1002/pssb.201200081}}.

\bibitem[Stachel et~al.(2014)Stachel, Budkin, Hagner, Bel'kov, Glazov,
  Tarasenko, Clowes, Ashley, Gilbertson, and Ganichev]{Stachel2014}
Stachel, S.; Budkin, G.; Hagner, U.; Bel'kov, V.; Glazov, M.; Tarasenko, S.;
  Clowes, S.; Ashley, T.; Gilbertson, A.; Ganichev, S.
\newblock Cyclotron-resonance-assisted photon drag effect in InSb/InAlSb
  quantum wells excited by terahertz radiation.
\newblock {\em Phys. Rev. B} {\bf 2014}, {\em 89},~115435.
\newblock {\url{https://doi.org/10.1103/PhysRevB.89.115435}}.

\bibitem[Delgado-Notario et~al.(2022)Delgado-Notario, Knap, Cleric{\`o},
  Salvador-S{\'a}nchez, Calvo-Gallego, Taniguchi, Watanabe, Otsuji, Popov,
  Fateev, et~al.]{Delgado2022}
Delgado-Notario, J.A.; Knap, W.; Cleric{\`o}, V.; Salvador-S{\'a}nchez, J.;
  Calvo-Gallego, J.; Taniguchi, T.; Watanabe, K.; Otsuji, T.; Popov, V.V.;
  Fateev, D.V.;  et~al.
\newblock Enhanced terahertz detection of multigate graphene nanostructures.
\newblock {\em Nanophotonics} {\bf 2022}, {\em 11},~519--529.
\newblock {\url{https://doi.org/10.1515/nanoph-2021-0573}}.

\bibitem[Guo et~al.(2023)Guo, Ma, Ou, Wang, Liu, Chen, Zheng, and
  Deng]{Guo2023}
Guo, Z.; Ma, C.; Ou, H.; Wang, X.; Liu, S.; Chen, H.; Zheng, S.; Deng, S.
\newblock Room--temperature terahertz detector based on monolayer graphene
  integrated with an asymmetric bowtie antenna.
\newblock {\em Photonics} {\bf 2023}, {\em 10},~576.
\newblock {\url{https://doi.org/10.3390/photonics10050576}}.

\end{thebibliography}

\end{document}